\documentclass[11pt]{article}
\usepackage{amsthm}
\usepackage{amsmath}
\usepackage{amsfonts}
\usepackage{amssymb}
\usepackage{graphicx}
\usepackage{authblk}
\usepackage[margin=0.8in]{geometry}
\usepackage{float}
\usepackage{caption}
\usepackage{subcaption}
\usepackage{tikz}
\usetikzlibrary{positioning,arrows.meta,calc}
\usepackage{xcolor}

\newtheorem{theorem}{Theorem}

\begin{document}

\title{An inverse $q$-Fourier transform and the symmetric $(q,\alpha)$-stable distribution}

\author[1]{Bal\'{a}zs S\'{a}ndor}
\author[2]{Henrique Santos Lima}
\author[1,3]{M\'{a}rk Honti}
\author[2,4,5,6]{Constantino Tsallis}

\affil[1]{Budapest University of Technology and Economics, Department of Hydraulic and Water Resources Engineering, M\"{u}egyetem rakpart 3, Budapest 1111, Hungary}

\affil[2]{Centro Brasileiro de Pesquisas Físicas, Rua Xavier Sigaud 150, Rio de Janeiro 22290-180, Brazil}

\affil[3]{HUN-REN-BME Water Management Research Group, M\"{u}egyetem rakpart 3, Budapest 1111, Hungary}

\affil[4]{Santa Fe Institute, 1399 Hyde Park Road, 87501 NM, Santa Fe, USA}

\affil[5]{Complexity Science Hub, Metternichgasse 8, 1030, Vienna, Austria}

\affil[6]{Dipartimento di Fisica e Astronomia Ettore Majorana, Via S. Sofia 64, 95123, Catania, Italy}

\maketitle

\begin{abstract}
We introduce an implicit inverse $q$-Fourier transform for a prescribed class of symmetric probability densities and demonstrate its applicability to symmetric $(q,\alpha)$-stable distributions. Using the Mellin transform, the nonlinear inversion problem is reduced to a Mellin--Barnes integral representation, which can be expressed in terms of the Fox $H$-function. A sufficient injectivity theorem establishes uniqueness of the transformation. The resulting implicit representation enables the reconstruction of the real-space probability density and the investigation of its scaling properties. In particular, we examine the local logarithmic decay exponent to characterize the crossover between finite-scale $q'$-Gaussian behavior and asymptotic $\alpha'$-stable power-law decay.
\end{abstract}

\section{Introduction}

The $q$-Fourier transform, introduced within the framework of nonextensive statistical mechanics \cite{Tsallis2023,Umarov2021}, constitutes a nonlinear generalization of the classical Fourier transform that plays a central role in the mathematical description of strongly correlated systems. Its analytical properties have been extensively investigated, particularly in connection with the transformation of $q$-Gaussian distributions and the associated functional differential equations \cite{Umarov2010b,Plastino2013}.

The invertibility of the $q$-Fourier transform has been the subject of discussion. Hilhorst \cite{Hilhorst2010} demonstrated that the $q$-Fourier transform is not generally one-to-one by constructing
infinite families of distinct probability densities with identical
$q$-Fourier transforms. Several approaches have subsequently been developed to address this nonuniqueness. In particular, a generalized inversion procedure is introduced \cite{Jauregui2011} based on a $q$-exponential representation of the Dirac delta distribution. The method reconstructs a probability density from the $q$-Fourier transforms of all its translated versions, thereby supplementing the information contained in the transform of the original density. For $1\leq q<2$, this approach establishes a one-to-one correspondence under suitable regularity and integrability conditions, without implying injectivity of the $q$-Fourier transform alone. Alternatively, Jauregui, Tsallis, and Curado
\cite{JaureguiTsallisCurado2011} investigated how additional
information supplied by $q$-moments can remove the degeneracy. Further mathematical developments were presented by \cite{PlastinoRocca2011,Plastino2012,Plastino2012b}, including inversion procedures based on extensions of the transform to the complex plane. An important development was provided by Umarov and Tsallis
\cite{Umarov2016}, who addressed the nonuniqueness of the inverse
$q$-Fourier transform identified by Hilhorst \cite{Hilhorst2010}. It is established that the limiting distribution in the $q$-central limit theorem \cite{Moyano2006,DuarteQueiros2007,Umarov2008b} is unique and cannot have compact support, thereby excluding the compactly supported alternatives generated by Hilhorst's invariance principle \cite{Hilhorst2010}. This result resolves the corresponding ambiguity in the characterization of the $q$-CLT attractor without establishing general injectivity of the $q$-Fourier transform. 

The symmetric $\alpha$-stable distributions play a fundamental role in the statistical description of anomalous diffusion and processes characterized by heavy-tailed fluctuations \cite{Metzler2000}. Their probability density functions generally lack elementary closed-form expressions, motivating the development of analytical representations in terms of special functions, particularly the Fox $H$-function \cite{Schneider1986,Rathie2016,Mathai2019}.

The symmetric $(q,\alpha)$-stable distributions \cite{Umarov2010} generalize classical symmetric $\alpha$-stable distributions by incorporating the effects of generalized statistical correlations through the parameter $q$. Whereas the classical $\alpha$-stable distributions are naturally characterized by their Fourier transforms, symmetric $(q,\alpha)$-stable distributions are characterized by their $q$-Fourier transforms.

In this study, we introduce an inverse $q$-Fourier transform based on the Mellin transform representation of the $q$-Fourier kernel, allowing the nonlinear integral equation associated with the $q$-Fourier transform to be reformulated in Mellin space. By applying the inverse Mellin transform, we obtain a Mellin--Barnes integral representation that provides the basis for reconstructing a function in real space. The nonlinear mapping in the $q$-Fourier transform does not uniquely determine the original density \cite{Hilhorst2010}. The Mellin--Barnes representation provides a constructive inverse
within a prescribed admissible function class. We establish a
sufficient injectivity theorem by restricting this class to positive
symmetric probability densities for which the nonlinear coordinate
transformation is strictly increasing.

In particular, we introduce the Mellin--Barnes representation of the symmetric $(q,\alpha)$-stable distribution. The scaling properties and connections to specific $q'$-Gaussian and $\alpha'$-stable distributions have also been investigated.

\section{Methods}

\subsection{The inverse Fourier transform of symmetric functions as a Mellin--Barnes integral}

The Fox-$H$ function of $2o+2p$ parameters is defined by the Mellin--Barnes integral as
\begin{equation}
H^{mn}_{op}\!\left[
  z \;\middle|\;
  \begin{array}{cccc}
    (a_{o},A_{o}) \\
    (b_{p},B_{p})
  \end{array}
\right]=\frac{1}{2\pi i}\int_L \chi(s)z^s \mathrm{d}s\,,
\end{equation}
where $z$ and $s$ are complex variables,
\begin{equation}
\chi(s)=\frac{\prod_{j=1}^m\Gamma(b_j-B_js)\prod_{j=1}^n\Gamma(1-a_j+A_js)}{\prod_{j=m+1}^p\Gamma(1-b_j+B_js)\prod_{j=n+1}^o\Gamma(a_j-A_js)}
\end{equation}
is the integral density, $L$ is a certain contour separating the poles of the two factors in the numerator, $o$ and $p$ are the total numbers of pairs $(a_j,A_j)$ and $(b_j,B_j)$, so that the denominator contains $p-m$ and $o-n$ Gamma functions. The Fox-$H$ function has the reciprocal form \cite{Metzler2000}
\begin{equation}
H^{m,n}_{o,p}\!\left[
  z \;\middle|\;
  \begin{array}{cccc}
    (a_{o},A_{o}) \\
    (b_{p},B_{p})
  \end{array}
\right]=H^{n,m}_{p,o}\!\left[
  \frac{1}{z} \;\middle|\;
  \begin{array}{cccc}
    (1-b_{p},B_{p}) \\
    (1-a_{o},A_{o})
  \end{array}
\right]\,.
\end{equation}

The Fourier transform of a real-valued, symmetric function $f(x)$ is
\begin{equation}
F[f](\omega)=2\int_{0}^{\infty}f(x)\cos(\omega x)\mathrm{d}x\,.
\end{equation}
Taking the Mellin transform w.r.t. the Fourier-space coordinate $\omega$ yields
\begin{equation}
\mathcal{M}[F](s)=\int_0^\infty \omega^{s-1}F[f](\omega)\mathrm{d}\omega=2\int_{0}^{\infty}f(x)\left[\int_0^\infty \omega^{s-1}\cos(\omega x)\mathrm{d}\omega\right]\mathrm{d}x\,,\label{eq:mft1}
\end{equation}
where
\begin{equation}
\int_0^\infty \omega^{s-1}\cos(\omega x)\mathrm{d}\omega=x^{-s}\frac{\sqrt{\pi}\,2^{s-1}\Gamma\left(\frac{s}{2}\right)}{\Gamma\left(\frac{1-s}{2}\right)}=x^{-s}\frac{\pi\Gamma(s)}{\Gamma\left(\frac{1+s}{2}\right)\Gamma\left(\frac{1-s}{2}\right)}\,.\label{eq:mft2}
\end{equation}
The cosine Mellin integral converges conditionally in the strip
$0<\Re(s)<1$. The interchange of integrations can be justified
by introducing an Abel regularization $e^{-\varepsilon\omega}$
and subsequently taking the limit $\varepsilon\to0^+$,
provided that the corresponding weighted integrability
conditions are satisfied. The same strip fixes the contour $L$ in the inverse Mellin transform below, namely $\Re(s)=c$ with $0<c<1$.

Substituting Eq. \eqref{eq:mft2} into Eq. \eqref{eq:mft1} results
\begin{equation}
\mathcal{M}[F](s)=\frac{2\pi\Gamma(s)}{\Gamma\left(\frac{1+s}{2}\right)\Gamma\left(\frac{1-s}{2}\right)}\int_{0}^{\infty}x^{-s}f(x)\mathrm{d}x\,.\label{eq:preMellinFT}
\end{equation}
The Mellin transform
\begin{equation}
\mathcal{M}[f](1-s)=\int_{0}^{\infty}x^{-s}f(x)\mathrm{d}x\label{eq:MellinFT}
\end{equation}
is identified, with which
\begin{equation}
\mathcal{M}[f](1-s)=\frac{\Gamma\left(\frac{1+s}{2}\right)\Gamma\left(\frac{1-s}{2}\right)}{2\pi\Gamma(s)}\mathcal{M}[F](s)\,,
\end{equation}
and
\begin{equation}
\mathcal{M}[f](s)=\frac{\Gamma\left(\frac{2-s}{2}\right)\Gamma\left(\frac{s}{2}\right)}{2\pi\Gamma(1-s)}\mathcal{M}[F](1-s)\,.
\end{equation}
The inverse Mellin transform recovers $f(x)$ as
\begin{equation}
f(x)=\frac{1}{2\pi i}\int_Lx^{-s}\mathcal{M}[f](s)\mathrm{d}s=\frac{1}{2\pi i}\int_Lx^{-s}\frac{\Gamma\left(\frac{2-s}{2}\right)\Gamma\left(\frac{s}{2}\right)}{2\pi\Gamma(1-s)}\mathcal{M}[F](1-s)\mathrm{d}s\,.\label{eq:inverseMellinFT}
\end{equation}

\subsection{The symmetric $\alpha$-stable distribution}

As an illustration of the above inversion procedure, consider the symmetric $\alpha$-stable distribution characterized by the Fourier transform
\begin{equation}
F[f_\alpha](\omega)=\exp(-\beta|\omega|^\alpha)\,,
\end{equation}
where $0<\alpha\leq2$ and $\beta>0$. Its Mellin transform is
\begin{equation}
\mathcal{M}[F](s)
=\int_0^\infty\omega^{s-1}\exp(-\beta\omega^\alpha)\mathrm{d}\omega
=\frac{1}{\alpha}\beta^{-s/\alpha}
\Gamma\left(\frac{s}{\alpha}\right)\,.
\end{equation}
Substitution into the inverse Mellin representation Eq. \eqref{eq:inverseMellinFT} yields
\begin{equation}
f_\alpha(x)=\frac{1}{2\pi i\alpha\beta^{1/\alpha}}
\int_L
\left(\frac{|x|}{\beta^{1/\alpha}}\right)^{-s}
\frac{
\Gamma\left(\frac{2-s}{2}\right)
\Gamma\left(\frac{s}{2}\right)
\Gamma\left(\frac{1-s}{\alpha}\right)
}{
2\pi\Gamma(1-s)
}
\mathrm{d}s\,.
\end{equation}
Using the reflection and duplication identities of the Gamma function, and performing the substitution $s\mapsto-s$ and identifying the resulting Mellin--Barnes integral with the definition of the Fox $H$-function, we arrive at
\begin{equation}
f_\alpha(x)=\frac{1}{\alpha\beta^{1/\alpha}}
H^{1,1}_{2,2}\!\left[
\frac{|x|}{\beta^{1/\alpha}}\;\middle|\;
\begin{array}{cc}
\left(1-\frac{1}{\alpha},\frac{1}{\alpha}\right),
&\left(\frac{1}{2},\frac{1}{2}\right)\\
(0,1),
&\left(\frac{1}{2},\frac{1}{2}\right)
\end{array}
\right]\,,
\label{eq:alpha_stable_H}
\end{equation}
which recovers the well-known Fox $H$-function representation of the symmetric $\alpha$-stable probability density function \cite{Schneider1986,Metzler2000}.

\section{Results}

\subsection{An implicit inverse $q$-Fourier transform of symmetric functions as a Mellin--Barnes integral}

The $q$-Fourier transform of a real-valued function $f(x)$ is
\begin{equation}
F_q[f](\xi)=\int_{-\infty}^{\infty}f(x)e_q\left(i\xi x [f(x)]^{q-1}\right)\mathrm{d}x\,,
\end{equation}
where
\begin{equation}
e_q(z)=[1+(1-q)z]^{\frac{1}{1-q}}
\end{equation}
is the $q$-exponential. Assuming that $f(x)$ is symmetric, i.e., $f(x)=f(-x)$, then
\begin{equation}
F_q[f](\xi)=\int_{0}^{\infty}f(x)\left[e_q\left(i\xi x [f(x)]^{q-1}\right)+e_q\left(-i\xi x [f(x)]^{q-1}\right)\right]\mathrm{d}x\,.
\end{equation}
The following conditions must hold for positivity
\begin{equation}
x[f(x)]^{q-1}>0\,,
\end{equation}
and absolute convergence
\begin{equation}
\int_0^\infty f(x)\,(x[f(x)]^{q-1})^{-\Re(s)}\mathrm{d}x<\infty\,.
\end{equation}
We take the Mellin transform w.r.t. the $q$-Fourier space coordinate $\xi$, and interchange the order of integration by assuming absolute convergence, as
\begin{equation}
\mathcal{M}[F_q](s)=\int_0^\infty \xi^{s-1}F_q[f](\xi)\mathrm{d}\xi=\int_{0}^{\infty}f(x)\left[\int_0^\infty\xi^{s-1}\left[e_q\left(i\xi x [f(x)]^{q-1}\right)+e_q\left(-i\xi x [f(x)]^{q-1}\right)\right]\mathrm{d}\xi\right]\mathrm{d}x\,.
\end{equation}
According to the Mellin scaling property
\begin{equation}
\int_0^\infty\xi^{s-1}e_q\left(\pm i\xi x [f(x)]^{q-1}\right)\mathrm{d}\xi=\left(x [f(x)]^{q-1}\right)^{-s}\int_0^\infty\xi^{s-1}e_q\left(\pm i\xi\right)\mathrm{d}\xi\,,
\end{equation}
and for $q>1$,
\begin{equation}
\int_0^\infty\xi^{s-1}e_q\left(\pm i\xi\right)\mathrm{d}\xi=e^{\pm\frac{i\pi s}{2}}(q-1)^{-s}\frac{\Gamma\left(\frac{1}{q-1}-s\right)\Gamma(s)}{\Gamma\left(\frac{1}{q-1}\right)}\,,
\end{equation}
where $e^{\pm\frac{i\pi s}{2}}$ is the principal-branch value obtained from $\int_0^\infty\xi^{s-1}(1+b\xi)^{-\nu}\mathrm{d}\xi=b^{-s}\Gamma(s)\Gamma(\nu-s)/\Gamma(\nu)$ with $b=\mp i(q-1)$.

Then, the Mellin transform of the $q$-Fourier transform can be written as
\begin{equation}
\mathcal{M}[F_q](s)=2(q-1)^{-s}\cos\left(\frac{\pi s}{2}\right)\frac{\Gamma\left(\frac{1}{q-1}-s\right)\Gamma(s)}{\Gamma\left(\frac{1}{q-1}\right)}\int_0^\infty f(x)\left(x[f(x)]^{q-1}\right)^{-s}\mathrm{d}x\,,
\end{equation}
where $0<\Re(s)<1/(q-1)$. We use the Euler reflection formula
\begin{equation}
\cos\left(\frac{\pi s}{2}\right)=\frac{\pi}{\Gamma\left(\frac{1+s}{2}\right)\Gamma\left(\frac{1-s}{2}\right)}\,,
\end{equation}
then
\begin{equation}
\mathcal{M}[F_q](s)=2\pi(q-1)^{-s}\frac{\Gamma\left(\frac{1}{q-1}-s\right)\Gamma(s)}{\Gamma\left(\frac{1}{q-1}\right)\Gamma\left(\frac{1+s}{2}\right)\Gamma\left(\frac{1-s}{2}\right)}\int_0^\infty f(x)\left(x[f(x)]^{q-1}\right)^{-s}\mathrm{d}x\,.\label{eq:preMellinqFT}
\end{equation}
Eq. \eqref{eq:preMellinqFT} corresponds to Eq. \eqref{eq:preMellinFT} in the extended workflow. Since
\begin{equation}
(q-1)^{-s}\frac{\Gamma\!\left(\frac{1}{q-1}-s\right)}{\Gamma\!\left(\frac{1}{q-1}\right)}\to1\,,\quad q\to1^+\,,
\end{equation}
Eq.~\eqref{eq:preMellinqFT} reduces to Eq.~\eqref{eq:preMellinFT}.

The association with the next step, Eq. \eqref{eq:MellinFT}, can not be done automatically. The intgeral of the non-linear form of the real-space function, $f(x)$ is expressed by the Mellin transform of the $q$-Fourier transform as
\begin{equation}
\int_0^\infty f(x)\left(x[f(x)]^{q-1}\right)^{-s}\mathrm{d}x=\frac{(q-1)^{s}}{2\pi}\frac{\Gamma\left(\frac{1}{q-1}\right)\Gamma\left(\frac{1+s}{2}\right)\Gamma\left(\frac{1-s}{2}\right)}{\Gamma\left(\frac{1}{q-1}-s\right)\Gamma(s)}\mathcal{M}[F_q](s)\,.\label{eq:qftmellin}
\end{equation}
The identification with a Mellin transform fails because $(x[f(x)]^{q-1})^{-s}$ is not a power of $x$.

\subsubsection{Nonlinear coordinate transformation}

In order to identify the integral
\[\int_0^\infty f(x)\left(x[f(x)]^{q-1}\right)^{-s}\mathrm{d}x\]
with a Mellin transform, we use the non-linear coordinate transformation
\begin{equation}
u(x)=x[f(x)]^{q-1}\,.
\end{equation}
Let $u(x)$ be strictly increasing on $(0,\infty)$, i.e.,
\begin{equation}
\frac{\mathrm{d}u}{\mathrm{d}x}=[f(x)]^{q-1}+(q-1)x[f(x)]^{q-2}\frac{\mathrm{d}f(x)}{\mathrm{d}x}>0\,.
\end{equation}
If $u$ is strictly increasing, it has an unambiguous inverse $x=x(u)$. Using the coordinate transformation, we obtain
\begin{equation}
f(x(u))=\left(\frac{u}{x(u)}\right)^{\frac{1}{q-1}}\,.
\end{equation}
The infinitesimal transformation is $\mathrm{d}x=(\mathrm{d}x/\mathrm{d}u)\mathrm{d}u$, and so
\begin{equation}
f(x)\mathrm{d}x=f(x(u))\frac{\mathrm{d}x}{\mathrm{d}u}\mathrm{d}u\,.\label{eq:fxu}
\end{equation}
We define
\begin{equation}
g(u)=f(x(u))\frac{\mathrm{d}x}{\mathrm{d}u}\,,
\end{equation}
then the transformation rule resolves as
\begin{equation}
\frac{\mathrm{d}u}{\mathrm{d}x}=\frac{\left(\frac{u}{x}\right)^{\frac{1}{q-1}}}{g(u)}\,,
\end{equation}
and Eq. \eqref{eq:fxu} reads as
\begin{equation}
u^{-\frac{1}{q-1}}g(u)\,\mathrm{d}u
=x^{-\frac{1}{q-1}}\,\mathrm{d}x\,.\label{eq:ux}
\end{equation}
For $1<q<2$, we extend $g(u)$ by zero outside
the range of the coordinate transformation.
We introduce the auxiliary function
\begin{equation}
G_F(u)=u^{\frac{2-q}{q-1}}
\int_u^\infty v^{-\frac{1}{q-1}}g(v)\,\mathrm{d}v.
\end{equation}
By construction, $\frac{\mathrm{d}}{\mathrm{d}u}\big[u^{\frac{q-2}{q-1}}G_F\big]=-u^{\frac{1}{1-q}}g(u)$, i.e., it is an antiderivative of $-u^{\frac{1}{1-q}}g(u)$, hence
\begin{equation}
g(u)=\frac{2-q}{q-1}G_F(u)-u\frac{\mathrm{d}G_F}{\mathrm{d}u}\,,
\end{equation}
and $g(u)=f\,\mathrm{d}x/\mathrm{d}u>0$ whenever $u(x)$ is strictly increasing. We can rewrite Eq. \eqref{eq:ux} as
\begin{equation}
\begin{aligned}
G_F(u(x))
&=u(x)^{\frac{2-q}{q-1}}
\int_x^\infty
x'^{-\frac{1}{q-1}}\,\mathrm{d}x'\\
&=\frac{q-1}{2-q}
\left(\frac{u(x)}{x}\right)^{\frac{2-q}{q-1}}\\
&=\frac{q-1}{2-q}f(x)^{2-q}\,,
\end{aligned}
\end{equation}
and Eq. \eqref{eq:ux} results in
\begin{equation}
f^{q-2}G_F\left(xf^{q-1}\right)+\frac{q-1}{q-2}=0\,.\label{eq:invqftshort}
\end{equation}
Applying the coordinate transformation, Eq. \eqref{eq:invqftshort} can be rewritten as
\begin{equation}
\left(\frac{x}{u}\right)^{\frac{2-q}{q-1}}G_F(u)+\frac{q-1}{q-2}=0\,,\label{eq:invqftshortu}
\end{equation}
from which the inverse coordinate transformation results
\begin{equation}
x(u)=u\left[\frac{2-q}{q-1}G_F(u)\right]^{-\frac{q-1}{2-q}}\,.\label{eq:xu}
\end{equation}

\subsubsection{The inverse $q$-Fourier transform}

The integral now can be rewritten as
\begin{equation}
\int_0^\infty f(x)\left(x[f(x)]^{q-1}\right)^{-s}\mathrm{d}x=\int_{u_0}^{u_\infty} g(u)u^{-s}\mathrm{d}u\,,
\end{equation}
where
\begin{equation}
u_0=\lim_{x\to0^+}x[f(x)]^{q-1}\,,\quad u_\infty=\lim_{x\to\infty}x[f(x)]^{q-1}\,.
\end{equation}
Assuming $f(x)\sim |x|^{-\mu}$, as $x\to\infty$, we have $x[f(x)]^{q-1}\sim x^{1-\mu(q-1)}$, as $x\to\infty$. If $1-\mu(q-1)>0$, then
\begin{equation}
u_\infty=\lim_{x\to\infty}x[f(x)]^{q-1}=\infty\,.
\end{equation}
The limit $u_0=0$ requires an additional assumption, for instance that $f(0)$ is finite, or more generally $f(x)=o\!\left(x^{-1/(q-1)}\right)$ as $x\to0^+$, then
\begin{equation}
u_0=\lim_{x\to0^+}x[f(x)]^{q-1}=0\,.
\end{equation}
Let us also mention that, since $\mu>1$ for a normalizable density, the condition implies $q<1+1/\mu<2$.

Extending $g(u)$ by zero outside the range of the
nonlinear coordinate transformation, as introduced
in the preceding subsection, we obtain
\begin{equation}
\int_0^\infty f(x)\left(x[f(x)]^{q-1}\right)^{-s}
\,\mathrm{d}x
=\int_0^\infty g(u)u^{-s}\,\mathrm{d}u
=\mathcal{M}[g](1-s).
\label{eq:integration_magic}
\end{equation}
For $0<\Re(s)<1$, the Mellin transform of
$G_F$ is
\begin{equation}
\mathcal{M}[G_F](s)
=
\int_0^\infty u^{s-1}
u^{\frac{2-q}{q-1}}
\left[
\int_u^\infty
v^{-\frac{1}{q-1}}g(v)\,\mathrm{d}v
\right]\mathrm{d}u.
\end{equation}
Interchanging the order of integration gives
\begin{equation}
\begin{aligned}
\mathcal{M}[G_F](s)
&=
\int_0^\infty
v^{-\frac{1}{q-1}}g(v)
\left[
\int_0^v
u^{s-1+\frac{2-q}{q-1}}\,\mathrm{d}u
\right]\mathrm{d}v\\
&=
\frac{1}{s+\frac{2-q}{q-1}}
\int_0^\infty v^{s-1}g(v)\,\mathrm{d}v\\
&=
\frac{\mathcal{M}[g](s)}
{s+\frac{2-q}{q-1}}.
\end{aligned}
\end{equation}
The interchange is justified by absolute convergence
in the stated strip. Using Eq. \eqref{eq:integration_magic}, we can rewrite Eq. \eqref{eq:qftmellin} as
\begin{equation}
\mathcal{M}[g](s)=\frac{(q-1)^{1-s}}{2\pi}\frac{\Gamma\left(\frac{1}{q-1}\right)\Gamma\left(\frac{2-s}{2}\right)\Gamma\left(\frac{s}{2}\right)}{\Gamma\left(\frac{1}{q-1}-1+s\right)\Gamma(1-s)}\mathcal{M}[F_q](1-s)\,.
\end{equation}
Using the previously obtained expression for
$\mathcal{M}[G_F](s)$, we find
\begin{equation}
\begin{aligned}
\mathcal{M}[G_F](s)
&=
\frac{(q-1)^{1-s}}{2\pi}
\frac{
\Gamma\left(\frac{1}{q-1}\right)
\Gamma\left(\frac{2-s}{2}\right)
\Gamma\left(\frac{s}{2}\right)
}{
\left(s+\frac{2-q}{q-1}\right)
\Gamma\left(\frac{1}{q-1}-1+s\right)
\Gamma(1-s)
}
\mathcal{M}[F_q](1-s).
\end{aligned}
\end{equation}
Applying the Gamma recurrence relation, we obtain
\begin{equation}
\mathcal{M}[G_F](s)
=
\frac{(q-1)^{1-s}}{2\pi}
\frac{
\Gamma\left(\frac{1}{q-1}\right)
\Gamma\left(\frac{2-s}{2}\right)
\Gamma\left(\frac{s}{2}\right)
}{
\Gamma\left(\frac{1}{q-1}+s\right)
\Gamma(1-s)
}
\mathcal{M}[F_q](1-s)\,.
\end{equation}
Consequently, Mellin inversion gives
\begin{equation}
G_F(u)=
\frac{1}{2\pi i}
\int_L u^{-s}
\frac{(q-1)^{1-s}}{2\pi}
\frac{
\Gamma\left(\frac{1}{q-1}\right)
\Gamma\left(\frac{2-s}{2}\right)
\Gamma\left(\frac{s}{2}\right)
}{
\Gamma\left(\frac{1}{q-1}+s\right)
\Gamma(1-s)
}
\mathcal{M}[F_q](1-s)\,\mathrm{d}s.\label{eq:contourG}
\end{equation}
Here $L$ is the vertical contour $\Re(s)=c$,
with $0<c<1$, and the integral is understood
as the limit of symmetric truncations. Thus, $G_F(u)$ is determined entirely by the
$q$-Fourier transform $F_q[f]$, independently
of any explicit knowledge of the density $f$. Applying Eq. \eqref{eq:contourG}, Eq. \eqref{eq:invqftshortu} defines an inverse $q$-Fourier transform in implicit form.

\subsection{A sufficient injectivity theorem}

\begin{theorem}
Let $1<q<2$, and let $\mathcal{F}$ be the class of symmetric
probability densities $f:\mathbb{R}\to(0,\infty)$ satisfying
\begin{enumerate}
    \item $f\in C([0,\infty))\cap C^1((0,\infty))$,
    with $0<f(0)<\infty$;
    \item the coordinate function
    \begin{equation}
    u_f(x)=x[f(x)]^{q-1}
    \end{equation}
    satisfies $u_f'(x)>0$ for every $x>0$.
\end{enumerate}
Let
\begin{equation}
b_f=\lim_{x\to\infty}u_f(x)\in(0,\infty],
\end{equation}
and interpret the contour integral defining $G_F$ in
Eq.~\eqref{eq:contourG} as a symmetrically truncated Mellin
inversion integral along a vertical line
$L=\{s\in\mathbb{C}:\Re(s)=c\}$, where $0<c<1$.

Then the function $G_{F_q[f]}$, reconstructed
from the $q$-Fourier transform by
Eq.~\eqref{eq:contourG}, satisfies the implicit inversion Eq.~\eqref{eq:invqftshort}. Consequently, the $q$-Fourier transform is injective on $\mathcal F$.
\end{theorem}

\begin{proof}
The implicit inversion identity follows from
Eq.~\eqref{eq:invqftshort}, established in
the preceding subsection for densities
satisfying the stated assumptions.
It remains to prove injectivity. Let $f_1,f_2\in\mathcal{F}$
satisfy
\begin{equation}
F_q[f_1]=F_q[f_2]=F.
\end{equation}
Write
\begin{equation}
u_j(x)=x[f_j(x)]^{q-1},
\qquad
b_j=\lim_{x\to\infty}u_j(x),
\qquad j=1,2,
\end{equation}
and denote the inverse functions by $x_j(u)$.

Because the two transforms coincide, their associated
functions $G_F$ coincide. The inversion identity Eq.~\eqref{eq:xu} gives
\begin{equation}
x_j(u)=
u\left[
\frac{2-q}{q-1}G_F(u)
\right]^{\frac{q-1}{q-2}},
\qquad 0<u<b_j.
\end{equation}
Consequently,
\begin{equation}
x_1(u)=x_2(u),
\qquad 0<u<\min\{b_1,b_2\}.
\end{equation}

We next prove that $b_1=b_2$. Suppose, without loss
of generality, that $b_1<b_2$. Since $x_1$ is the
inverse of a strictly increasing function with
upper endpoint $b_1$,
\begin{equation}
\lim_{u\to b_1^-}x_1(u)=\infty.
\end{equation}
On the other hand, $b_1$ is an interior point of
$(0,b_2)$, so continuity of $x_2$ gives
\begin{equation}
\lim_{u\to b_1^-}x_2(u)
=x_2(b_1)<\infty.
\end{equation}
This contradicts $x_1(u)=x_2(u)$ on $(0,b_1)$.
Therefore $b_1=b_2=:b$.

It follows that
\begin{equation}
x_1(u)=x_2(u),\qquad 0<u<b.
\end{equation}
Taking inverse functions yields
\begin{equation}
u_1(x)=u_2(x),\qquad x>0.
\end{equation}
Since
\begin{equation}
f_j(x)=\left(\frac{u_j(x)}{x}\right)^{\frac1{q-1}},
\end{equation}
we conclude that
\begin{equation}
f_1(x)=f_2(x),\qquad x>0.
\end{equation}
Continuity gives equality at $x=0$, and evenness
extends the equality to all $x\in\mathbb{R}$. Thus $f_1=f_2$, proving that the $q$-Fourier
transform is injective on $\mathcal{F}$.
\end{proof}

The non-injectivity of the nonlinear \(q\)-Fourier transform demonstrated by Hilhorst \cite{Hilhorst2010} can be understood in terms of the coordinate transformation \(u(x)=x[f(x)]^{q-1}\). When this transformation is nonmonotonic, multiple inverse branches contribute to the transformed density \(g(u)\), allowing distinct probability densities to produce the same \(q\)-Fourier transform. The present theorem excludes this ambiguity by restricting the domain to even, strictly positive probability densities for which \(u(x)\) is strictly increasing on the positive half-line. In this single-branch setting, the weighted-tail function \(G_F(u)\), reconstructed from the \(q\)-Fourier transform, uniquely determines the inverse coordinate function and hence the original density. Consequently, the \(q\)-Fourier transform is injective on the admissible class \(\mathcal F\). This result is consistent with Hilhorst's non-injectivity results on broader function classes and does not apply to the \(q\)-Gaussian densities considered therein, whose coordinate transformations are nonmonotonic.

Since the \(q\)-Fourier transform is injective on \(\mathcal F\) and every mapping is surjective onto its image, the restricted mapping $F_q:\mathcal F\longrightarrow F_q[\mathcal F]$ is bijective. Moreover, the implicit inversion identity in Eq. \(\eqref{eq:invqftshort}\), together with the explicit reconstruction of the inverse coordinate function \(X_F(u)\), provides a constructive inverse $F_q^{-1}:F_q[\mathcal F]\longrightarrow\mathcal F$. This bijectivity statement concerns only the image \(F_q[\mathcal F]\) and does not imply surjectivity onto a larger prescribed function space. A characterization of the image \(F_q[\mathcal F]\) would require additional conditions and lies beyond the scope of the present work.

\subsection{The symmetric $(q,\alpha)$-stable distribution}

For \(1\le q<2\) and \(0<\alpha<2\), the symmetric $(q,\alpha)$-stable distribution is defined with the \(q\)-Fourier transform \cite{Umarov2010}
\begin{equation}
F_q[f](\xi)=e_q(-\beta|\xi|^\alpha),\qquad \beta>0.\label{eq:qFtqalpha}
\end{equation}
The $|x| \to\infty$ asymptotics in the real-space follow
\begin{equation}
f(x)\sim C|x|^{-\frac{1+\alpha}{1+\alpha(q-1)}},
\qquad C>0.
\end{equation}
The corresponding coordinate transformation \(u(x)=xf(x)^{q-1}\) satisfies
\begin{equation}
u(x)\sim C^{q-1}x^{\frac{2-q}{1+\alpha(q-1)}}
\longrightarrow\infty
\end{equation}
as \(x\to\infty\). Furthermore, \(u(x)\to0\) as \(x\to0^+\), provided \(f(0)\) is finite. These endpoint properties are necessary for the coordinate transformation to map \((0,\infty)\) onto \((0,\infty)\), but they do not establish its global invertibility. Application of the restricted inverse \(q\)-Fourier transform additionally requires \(f\) to be strictly positive, sufficiently regular, and to satisfy
\begin{equation}
\frac{d}{dx}\left(x[f(x)]^{q-1}\right)>0
\end{equation}
for all \(x>0\). Under these conditions, the injectivity theorem guarantees uniqueness of the density within the admissible class. The Mellin inversion contour must be chosen along \(\Re(s)=c\), where
\begin{equation}
\max\left\{0,1-\frac{\alpha}{q-1}\right\}<c<1.
\end{equation}

We introduce
\begin{equation}
z=\beta|\xi|^\alpha\,,\quad \xi=\left(\frac{z}{\beta}\right)^{\frac{1}{\alpha}}\,,\quad \mathrm{d}\xi=\frac{1}{\alpha z}\left(\frac{z}{\beta}\right)^{\frac{1}{\alpha}}\mathrm{d}z\,,
\end{equation}
with which the Mellin transform of Eq. \eqref{eq:qFtqalpha} is
\begin{equation}
\mathcal{M}[F_q](s)=\int_0^\infty \xi^{s-1}e_q\left(-\beta|\xi|^\alpha\right)\mathrm{d}\xi=\frac{\beta^{-\frac{s}{\alpha}}}{\alpha}\int_0^\infty z^{\frac{s-\alpha}{\alpha}}e_q(-z)\mathrm{d}z=\frac{\Gamma\left(\frac{s}{\alpha}\right)\Gamma\left(\frac{1}{q-1}-\frac{s}{\alpha}\right)}{\alpha\beta^{\frac{s}{\alpha}}(q-1)^{\frac{s}{\alpha}}\Gamma\left(\frac{1}{q-1}\right)}\,,
\end{equation}
then
\begin{equation}
\mathcal{M}[F_q](1-s)=\frac{\Gamma\left(\frac{1-s}{\alpha}\right)\Gamma\left(\frac{1}{q-1}-\frac{1-s}{\alpha}\right)}{\alpha\beta^{\frac{1-s}{\alpha}}(q-1)^{\frac{1-s}{\alpha}}\Gamma\left(\frac{1}{q-1}\right)}\,,
\end{equation}
Eq. \eqref{eq:contourG} results
\begin{equation}
G_F(u)=\frac{(q-1)^{1-\frac{1}{\alpha}}}{2\alpha\pi\beta^{\frac{1}{\alpha}}}\frac{1}{2\pi i}\int_L\left(\frac{\beta^{\frac{1}{\alpha}}}{(q-1)^{1-\frac{1}{\alpha}}u}\right)^s\frac{\Gamma\left(\frac{s}{2}\right)\Gamma\left(\frac{2-s}{2}\right)\Gamma\left(\frac{1-s}{\alpha}\right)\Gamma\left(\frac{1}{q-1}-\frac{1-s}{\alpha}\right)}{\Gamma\left(\frac{1}{q-1}+s\right)\Gamma(1-s)}\mathrm{d}s\,,\label{eq:gfu}
\end{equation}
and Eq. \eqref{eq:invqftshort} yields
\begin{equation}
f^{q-2}\frac{(q-1)^{1-\frac{1}{\alpha}}}{2\alpha\pi\beta^{\frac{1}{\alpha}}}\frac{1}{2\pi i}\int_L\left(\frac{\beta^{\frac{1}{\alpha}}}{(q-1)^{1-\frac{1}{\alpha}}xf^{q-1}}\right)^s\frac{\Gamma\left(\frac{s}{2}\right)\Gamma\left(\frac{2-s}{2}\right)\Gamma\left(\frac{1-s}{\alpha}\right)\Gamma\left(\frac{1}{q-1}-\frac{1-s}{\alpha}\right)}{\Gamma\left(\frac{1}{q-1}+s\right)\Gamma(1-s)}\mathrm{d}s+\frac{q-1}{q-2}=0\,.\label{eq:qa}
\end{equation}

\begin{theorem}\label{theorem:admissibility}
Let $1<q<2$, $0<\alpha<2$, and $\beta>0$.
The symmetric $(q,\alpha)$-stable density defined
implicitly by Eq.~\eqref{eq:qa} belongs to the
admissible function class $\mathcal F$ if and only if
\begin{equation}
\alpha>q-1
\end{equation}
and
\begin{equation}
g(u)=\frac{2-q}{q-1}G_F(u)
-u\frac{\mathrm{d}G_F}{\mathrm{d}u}>0
\label{eq:regularity_qa}
\end{equation}
for every $u>0$.
\end{theorem}

\begin{proof}
For $\alpha<q-1$, the dominant pole contributing to
the small-$u$ asymptotic expansion of the Mellin--Barnes
integral occurs at $s=1-\alpha/(q-1)$, yielding
\begin{equation}
G_F(u)\sim C u^{\frac{\alpha}{q-1}-1},
\qquad u\to0^+,
\end{equation}
where $C>0$. For $\alpha=q-1$, the poles at $s=0$
merge into a double pole, resulting in a logarithmic
divergence. In both cases, $f(0)=\infty$.
For $\alpha>q-1$, the simple pole at $s=0$ yields
a finite positive central density. Hence,
$\alpha>q-1$ is necessary and sufficient for the
finiteness of the central density.

By the definition of the auxiliary function,
\begin{equation}
G_F(u)=u^{\frac{2-q}{q-1}}
\int_u^\infty v^{-\frac{1}{q-1}}g(v)\,\mathrm{d}v,
\end{equation}
strict positivity of $g(u)$ implies strict positivity
of $G_F(u)$ and, consequently, of the reconstructed
density. The integral relation follows from
Eq.~\eqref{eq:regularity_qa} and the vanishing
boundary term at infinity, ensured by the large-$u$
asymptotic behavior of $G_F(u)$.

Differentiating the inverse coordinate transformation
given by Eq.~\eqref{eq:xu} yields
\begin{equation}
\frac{\mathrm{d}x}{\mathrm{d}u}
=\frac{x(u)}{u}\frac{q-1}{2-q}
\frac{g(u)}{G_F(u)}
=\frac{g(u)}{f(x(u))}.
\end{equation}
Thus, strict positivity of $g(u)$ is equivalent
to the global regularity condition
$\mathrm{d}u/\mathrm{d}x>0$ for the positive
reconstructed density.

Furthermore, the small- and large-$u$ asymptotic
properties of $G_F(u)$ ensure that
$x(u)\to0$ as $u\to0^+$ and $x(u)\to\infty$ as
$u\to\infty$. The smoothness of the Mellin--Barnes
representation ensures the required differentiability,
while normalization follows from the Mellin representation
of $g(u)$, since $\lim_{s\to1}\Gamma((1-s)/\alpha)/\Gamma(1-s)=\alpha$, and the remaining Gamma factors yield
\begin{equation}
\int_0^\infty f(x)\,\mathrm{d}x
=\int_0^\infty g(u)\,\mathrm{d}u
=\lim_{s\to1}\mathcal M[g](s)=\frac12.
\end{equation}
By uniqueness of the Mellin transform, the reconstructed
density reproduces the prescribed $q$-Fourier transform.
Conversely, for $f\in\mathcal F$, positivity of $f(x)$
and $\mathrm{d}u/\mathrm{d}x$ implies $g(u)>0$ through
the density transformation relation.
The stated conditions are therefore necessary and
sufficient for membership in $\mathcal F$.
\end{proof}

A Fox-$H$ function is identified as
\begin{gather}
H^{2,2}_{3,3}\!\left[
  \frac{\beta^{\frac{1}{\alpha}}}{(q-1)^{1-\frac{1}{\alpha}}xf^{q-1}} \;\middle|\;
  \begin{array}{cccc}
    \left(1,\frac{1}{2}\right), & \left(\frac{q-2}{q-1}+\frac{1}{\alpha}, \frac{1}{\alpha}\right), & \left(1,1\right)\\
    \left(1,\frac{1}{2}\right), &\left(\frac{1}{\alpha}, \frac{1}{\alpha}\right), & \left(\frac{q-2}{q-1}, 1\right)
  \end{array}
  \right]=\nonumber\\\\
=\frac{1}{2\pi i}\int_L\left(\frac{\beta^{\frac{1}{\alpha}}}{(q-1)^{1-\frac{1}{\alpha}}xf^{q-1}}\right)^s\frac{\Gamma\left(\frac{s}{2}\right)\Gamma\left(\frac{2-s}{2}\right)\Gamma\left(\frac{1-s}{\alpha}\right)\Gamma\left(\frac{1}{q-1}-\frac{1-s}{\alpha}\right)}{\Gamma\left(\frac{1}{q-1}+s\right)\Gamma(1-s)}\mathrm{d}s\,,
\end{gather}
with which Eqs. \eqref{eq:gfu} and \eqref{eq:qa} are rewritten as
\begin{equation}
G_F(u)=\frac{(q-1)^{1-\frac{1}{\alpha}}}{2\alpha\pi\beta^{\frac{1}{\alpha}}}H^{2,2}_{3,3}\!\left[
  \frac{\beta^{\frac{1}{\alpha}}}{(q-1)^{1-\frac{1}{\alpha}}u} \;\middle|\;
  \begin{array}{cccc}
    \left(1,\frac{1}{2}\right), & \left(\frac{q-2}{q-1}+\frac{1}{\alpha}, \frac{1}{\alpha}\right), & \left(1,1\right)\\
    \left(1,\frac{1}{2}\right), &\left(\frac{1}{\alpha}, \frac{1}{\alpha}\right), & \left(\frac{q-2}{q-1}, 1\right)
  \end{array}
  \right]\,,\label{eq:gfuh}
\end{equation}
and
\begin{equation}
f^{q-2}\frac{(q-1)^{1-\frac{1}{\alpha}}}{2\alpha\pi\beta^{\frac{1}{\alpha}}}H^{2,2}_{3,3}\!\left[
  \frac{\beta^{\frac{1}{\alpha}}}{(q-1)^{1-\frac{1}{\alpha}}xf^{q-1}} \;\middle|\;
  \begin{array}{cccc}
    \left(1,\frac{1}{2}\right), & \left(\frac{q-2}{q-1}+\frac{1}{\alpha}, \frac{1}{\alpha}\right), & \left(1,1\right)\\
    \left(1,\frac{1}{2}\right), &\left(\frac{1}{\alpha}, \frac{1}{\alpha}\right), & \left(\frac{q-2}{q-1}, 1\right)
  \end{array}
  \right]+\frac{q-1}{q-2}=0\,.
\end{equation}

\begin{figure}[htbp]
\centering
\includegraphics[width=\textwidth]{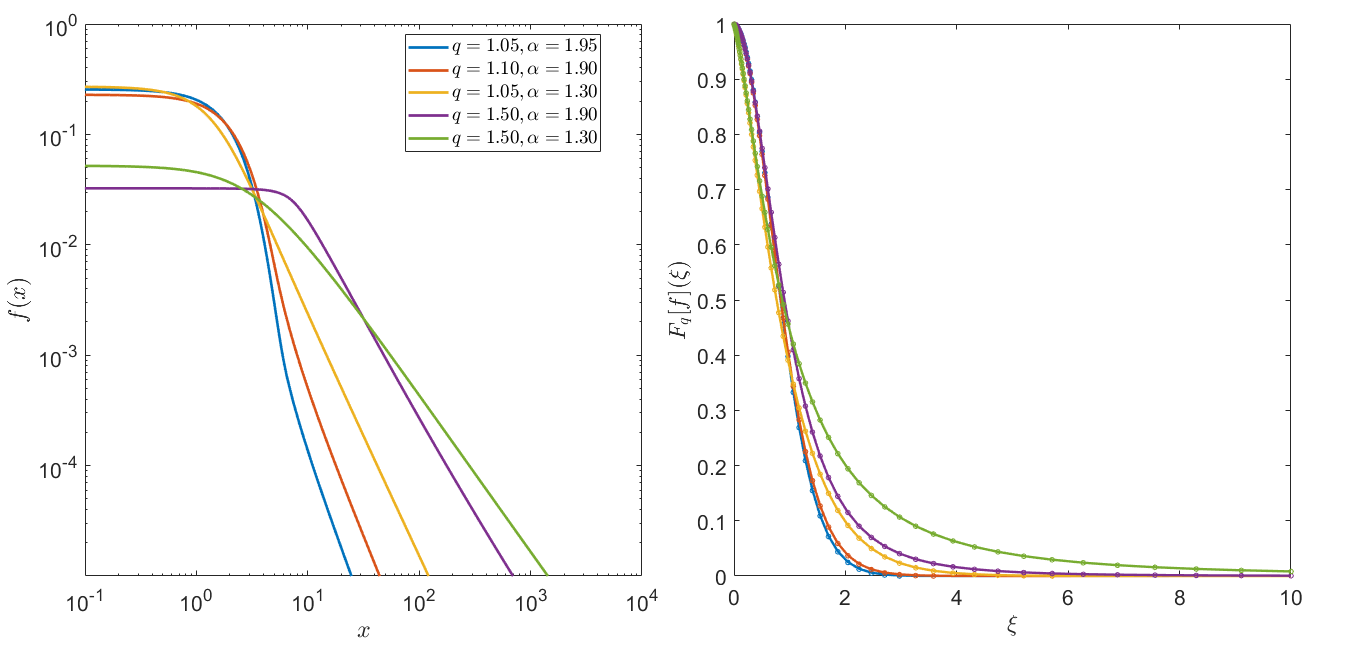}
\caption{The symmetric $(q,\alpha)$-stable distributions (left) and its $q$-Fourier transform verification (right) for five parameter combinations.}
\label{fig:density}
\end{figure}

Figure~\ref{fig:density} presents the symmetric $(q,\alpha)$-stable distributions by evaluating its Mellin--Barnes integral form of Eq. \eqref{eq:qa}, for five representative parameter combinations, together with numerical verification with the $q$-Fourier transform. The reconstructed densities exhibit distinct decay rates depending on $q$ and $\alpha$. The numerical $q$- Fourier transforms (circles) closely reproduce the prescribed target function, Eq. \eqref{eq:qFtqalpha}, shown by solid lines, with $\beta=1$. This agreement provides a numerical consistency check of the Mellin--Barnes inversion procedure.

\subsubsection{The $\alpha$-stable distribution}

We introduce $\varepsilon=q-1$ in the implicit equation Eq. \eqref{eq:qa},
\begin{equation}
f^{\varepsilon-1}\frac{\varepsilon^{1-\frac{1}{\alpha}}}{2\alpha\pi\beta^{\frac{1}{\alpha}}}\frac{1}{2\pi i}\int_L\left(\frac{\beta^{\frac{1}{\alpha}}}{\varepsilon^{1-\frac{1}{\alpha}}xf^\varepsilon}\right)^s\frac{\Gamma\left(\frac{s}{2}\right)\Gamma\left(\frac{2-s}{2}\right)\Gamma\left(\frac{1-s}{\alpha}\right)\Gamma\left(\frac{1}{\varepsilon}-\frac{1-s}{\alpha}\right)}{\Gamma\left(\frac{1}{\varepsilon}+s\right)\Gamma(1-s)}\mathrm{d}s+\frac{\varepsilon}{\varepsilon-1}=0\,.
\end{equation}
Assuming $q\to1^+$, i.e. $\varepsilon\to0^+$, we get
\begin{equation}
\frac{\Gamma\left(\frac{1}{\varepsilon}-\frac{1-s}{\alpha}\right)}{\Gamma\left(\frac{1}{\varepsilon}+s\right)}\sim\varepsilon^{\frac{1+(\alpha-1)s}{\alpha}}\,,
\end{equation}
and formally we can write that
\begin{equation}
\frac{f^{\varepsilon-1}}{2\alpha\pi\beta^{\frac{1}{\alpha}}}\frac{1}{2\pi i}\int_L\left(\frac{\beta^{\frac{1}{\alpha}}}{xf^\varepsilon}\right)^s\frac{\Gamma\left(\frac{s}{2}\right)\Gamma\left(\frac{2-s}{2}\right)\Gamma\left(\frac{1-s}{\alpha}\right)}{\Gamma(1-s)}\mathrm{d}s+\frac{1}{\varepsilon-1}=0\,.
\end{equation}
Assuming $f=f_\varepsilon(x)>0$ converges to a finite positive $f_0(x)$, we have $f^{\varepsilon-1}\to f_0^{-1}$, $f^\varepsilon\to1$, and the formal limiting equation is
\begin{equation}
\frac{1}{2\alpha\pi\beta^{\frac{1}{\alpha}}f_0}\frac{1}{2\pi i}\int_L\left(\frac{\beta^{\frac{1}{\alpha}}}{x}\right)^s\frac{\Gamma\left(\frac{s}{2}\right)\Gamma\left(\frac{2-s}{2}\right)\Gamma\left(\frac{1-s}{\alpha}\right)}{\Gamma(1-s)}\mathrm{d}s-1=0\,,
\end{equation}
from which
\begin{equation}
f_0=\frac{1}{2\alpha\pi\beta^{\frac{1}{\alpha}}}\frac{1}{2\pi i}\int_L\left(\frac{\beta^{\frac{1}{\alpha}}}{x}\right)^s\frac{\Gamma\left(\frac{s}{2}\right)\Gamma\left(\frac{2-s}{2}\right)\Gamma\left(\frac{1-s}{\alpha}\right)}{\Gamma(1-s)}\mathrm{d}s
\end{equation}
is the Mellin--Barnes representation of the symmetric $\alpha$-stable distribution.

\subsubsection{Scaling properties}
\label{section:tail}

The symmetric $(q,\alpha)$-stable distribution exhibits the
\begin{equation}
f(x)\sim |x|^{-\frac{1+\alpha}{1+\alpha(q-1)}}
\end{equation}
far-tail behavior. This far-tail exponent coincides with that of a symmetric $\alpha'$-stable distribution, where
\begin{equation}
f(x)\sim |x|^{-(1+\alpha')},
\end{equation}
from which
\begin{equation}
\alpha'=\frac{\alpha(2-q)}{1+\alpha(q-1)}.
\end{equation}

The symmetric $(q,\alpha)$-stable distribution holds the same $q$ value in both real-space and $q$-FT form. To compare with a $q'$-Gaussian
\begin{equation}
f(x)=\frac{\sqrt{\beta}}{C_{q'}}e_{q'}\left(-\beta x^2\right)\,,
\end{equation}
where, for $1<q'<3$, $C_{q'} = \frac{\sqrt{\pi}}{\sqrt{q'-1}}\frac{\Gamma\left(\frac{3-q'}{2(q'-1)}\right)}{\Gamma\left( \frac{1}{q'-1}\right)}$ with
\begin{equation}
f(x)\sim |x|^{-\frac{2}{q'-1}}
\end{equation}
far-tail behavior, we assume its $q'$-FT form as
\begin{equation}
F_{q'}[f](\xi) =e_{q_1}\left(-\beta_1 \xi^2\right)\,,
\end{equation}
where $q_1 = \frac{1+q'}{3-q'}$, $\beta_1 = \frac{3-q'}{8 \beta^{2-q'} \cdot C_{q'}^{2(q'-1)}}$, respectively. Assuming the unit Fourier-space scale parameter
$\beta_1=1$, the corresponding real-space
scale parameter is
\begin{equation}
\beta=
\left[
\frac{3-q'}
{8C_{q'}^{2(q'-1)}}
\right]^{\frac{1}{2-q'}}.
\end{equation}

The intermediate region of the symmetric $(q,\alpha)$-stable distribution is associated to the $q'$-Gaussian with far-tail behavior expressed by \cite{DuarteQueiros2007}
\begin{equation}
f(x)\sim |x|^{-\frac{2(1-q)-\alpha(3-q)}{2(1-q)}}.
\end{equation}
Equating the exponent with the far-tail exponent of the $q'$-Gaussian yields
\begin{equation}
q'=\frac{\alpha(q-3)-6(q-1)}{\alpha(q-3)-2(q-1)}.
\end{equation}

Let $\gamma(x)$ denote the local logarithmic tail exponent,
\begin{equation}
\gamma(x)=-\frac{\mathrm{d}\ln f(x)}{\mathrm{d}\ln x},
\end{equation}
which admits the parametric representation
\begin{equation}
\gamma(x(u))=
-\frac{u}{(q-1)g(u)}
\frac{\mathrm{d}G_F}{\mathrm{d}u}.
\label{eq:gamma_fox}
\end{equation}
Theorem \ref{theorem:admissibility} imposes an upper
bound on the local logarithmic decay exponent,
as
\begin{equation}
\frac{\mathrm{d}\ln u}{\mathrm{d}\ln x}
=1-(q-1)\gamma(x)>0,
\end{equation}
consequently
\begin{equation}
\gamma(x)<\frac{1}{q-1},\qquad \forall\,x\in\mathbb R.
\end{equation}

A point $x_*=x(u_*)$ is a stationary point of
$\gamma(x)$ if and only if
\begin{equation}
\left.\frac{\mathrm{d}\gamma(x)}{\mathrm{d}\ln x}\right|_{x=x_*}=0,
\end{equation}
i.e.
\begin{equation}
\left.
\left[
G_F\frac{\mathrm{d}G_F}{\mathrm{d}u}
+uG_F\frac{\mathrm{d}^2G_F}{\mathrm{d}u^2}
-u\left(\frac{\mathrm{d}G_F}{\mathrm{d}u}\right)^2
\right]\right|_{u=u_*}=0.
\label{eq:stationary_fox}
\end{equation}
For $0<\alpha<2$, the exponential decay of the
Mellin--Barnes integrand along the vertical contour,
as follows from Stirling's asymptotic formula,
justifies differentiation under the integral sign
to any finite order for $u>0$. The corresponding physical coordinate and local
tail exponent are given by
\begin{equation}
x_*=u_*
\left[
\frac{2-q}{q-1}G_F(u_*)
\right]^{-\frac{q-1}{2-q}},
\label{eq:x_star_fox}
\end{equation}
and
\begin{equation}
\gamma_*=
-\frac{u_*}{(q-1)g(u_*)}
\left.\frac{\mathrm{d}G_F}{\mathrm{d}u}
\right|_{u=u_*}.
\end{equation}

\begin{theorem}
Let the reconstructed symmetric $(q,\alpha)$-stable
density belong to the admissible function class
$\mathcal F$, and let $u_*>0$ satisfy the stationary-point
condition given by Eq.~\eqref{eq:stationary_fox}.
Then $x_*=x(u_*)$ is a nondegenerate strict local maximum
of the local logarithmic tail exponent if and only if
\begin{equation}
\left.
\frac{\mathrm{d}^3\ln G_F}
{\mathrm{d}(\ln u)^3}
\right|_{u=u_*}>0.
\label{eq:maximum_condition}
\end{equation}
\end{theorem}

\begin{proof}
Logarithmic differentiation of the parametric
representation of the reconstructed density yields
\begin{equation}
\frac{\mathrm{d}\ln f}{\mathrm{d}\ln u}
=
\frac{1}{2-q}
\frac{\mathrm{d}\ln G_F}{\mathrm{d}\ln u},
\end{equation}
whereas Eq.~\eqref{eq:xu} gives
\begin{equation}
\frac{\mathrm{d}\ln x}{\mathrm{d}\ln u}
=
1-\frac{q-1}{2-q}
\frac{\mathrm{d}\ln G_F}{\mathrm{d}\ln u}.
\end{equation}
Consequently, the chain rule yields
\begin{equation}
\gamma(x(u))=
-\frac{
\frac{\mathrm{d}\ln G_F}{\mathrm{d}\ln u}
}{
2-q-(q-1)
\frac{\mathrm{d}\ln G_F}{\mathrm{d}\ln u}
}.
\end{equation}
Using the relation
\begin{equation}
g(u)=\frac{2-q}{q-1}G_F(u)
-u\frac{\mathrm{d}G_F}{\mathrm{d}u},
\end{equation}
we recover Eq.~\eqref{eq:gamma_fox}.

Differentiating the local logarithmic decay exponent
with respect to $\ln x$ gives
\begin{equation}
\frac{\mathrm{d}\gamma}{\mathrm{d}\ln x}
=
-\frac{(2-q)^2G_F^3(u)}
{(q-1)^3g^3(u)}
\frac{\mathrm{d}^2\ln G_F}
{\mathrm{d}(\ln u)^2}.
\end{equation}
Since admissibility ensures $G_F(u)>0$ and $g(u)>0$
for every $u>0$, the stationary-point condition
reduces to
\begin{equation}
\left.
\frac{\mathrm{d}^2\ln G_F}
{\mathrm{d}(\ln u)^2}
\right|_{u=u_*}=0.
\end{equation}
Expanding the logarithmic derivative yields
Eq.~\eqref{eq:stationary_fox}.

At a stationary point, further differentiation gives
\begin{equation}
\left.
\frac{\mathrm{d}^2\gamma}
{\mathrm{d}(\ln x)^2}
\right|_{x=x_*}
=
-\frac{(2-q)^3G_F^4(u_*)}
{(q-1)^4g^4(u_*)}
\left.
\frac{\mathrm{d}^3\ln G_F}
{\mathrm{d}(\ln u)^3}
\right|_{u=u_*}.
\end{equation}
The prefactor preceding the third logarithmic
derivative is strictly negative. Hence,
Eq.~\eqref{eq:maximum_condition} is sufficient
for a nondegenerate strict local maximum.
Finally, substitution of $u_*$ into the parametric
representations of $x$ and $\gamma$ yields
$x_*$ and $\gamma_*$, respectively.
\end{proof}

\begin{figure}[htbp]
\centering
\includegraphics[width=\textwidth]{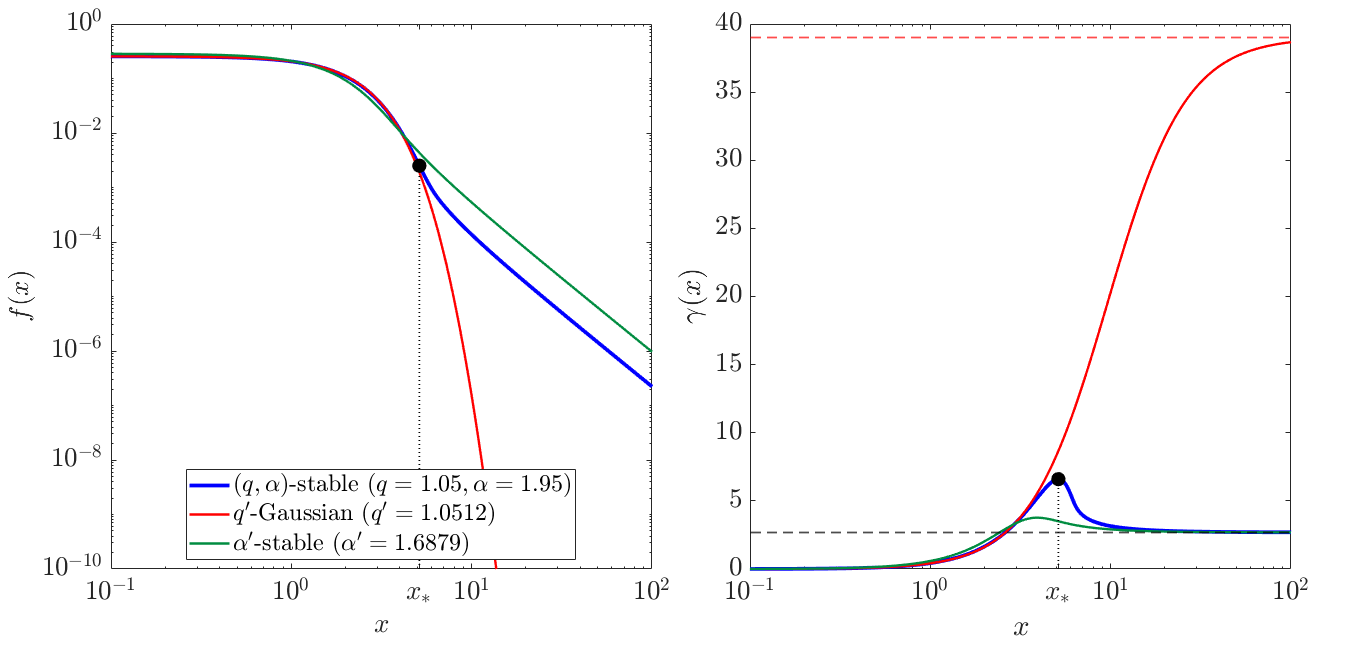}
\caption{The symmetric $(q,\alpha)$-stable distribution with the corresponding $q'$-Gaussian and $\alpha'$-stable distributions (left) and local logarithmic decay exponents (right). The filled black circles indicate the characteristic scale $x_*$.}
\label{fig:q05a95}
\end{figure}

\begin{figure}[htbp]
\centering
\includegraphics[width=\textwidth]{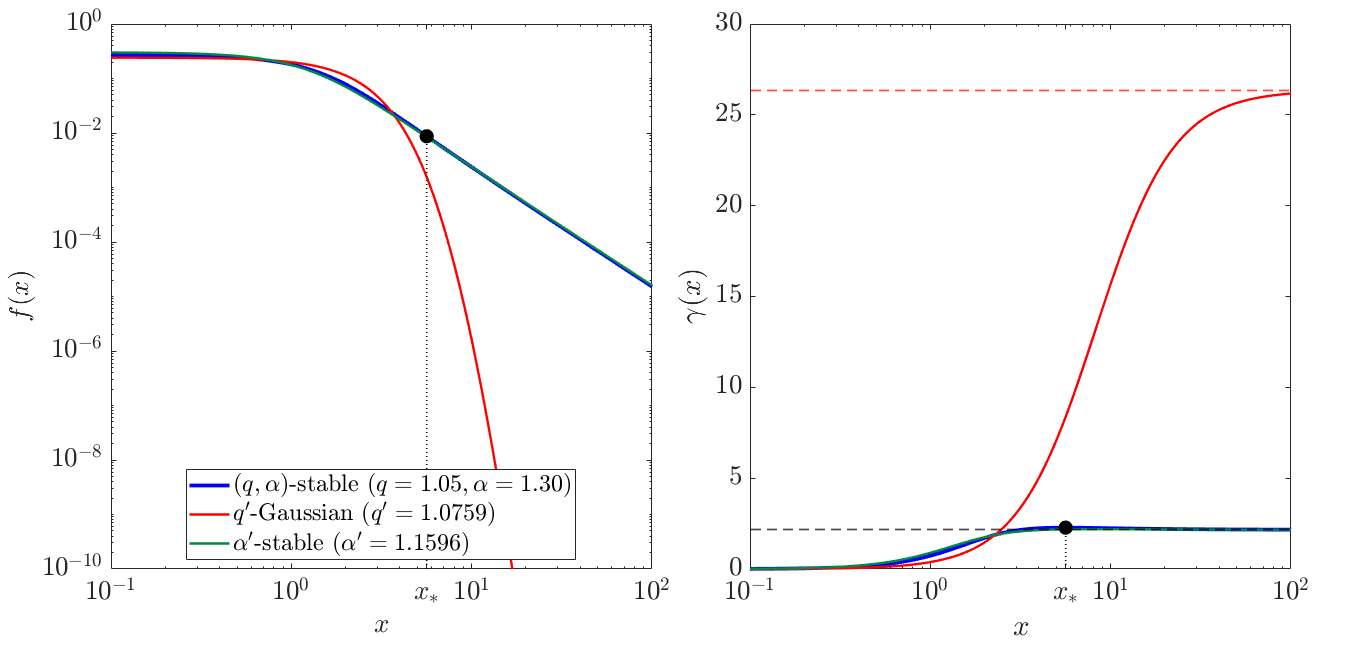}
\caption{The symmetric $(q,\alpha)$-stable distribution with the corresponding $q'$-Gaussian and $\alpha'$-stable distributions (left) and local logarithmic decay exponents (right). The filled black circles indicate the characteristic scale $x_*$.}
\label{fig:q05a30}
\end{figure}

\begin{figure}[htbp]
\centering
\includegraphics[width=\textwidth]{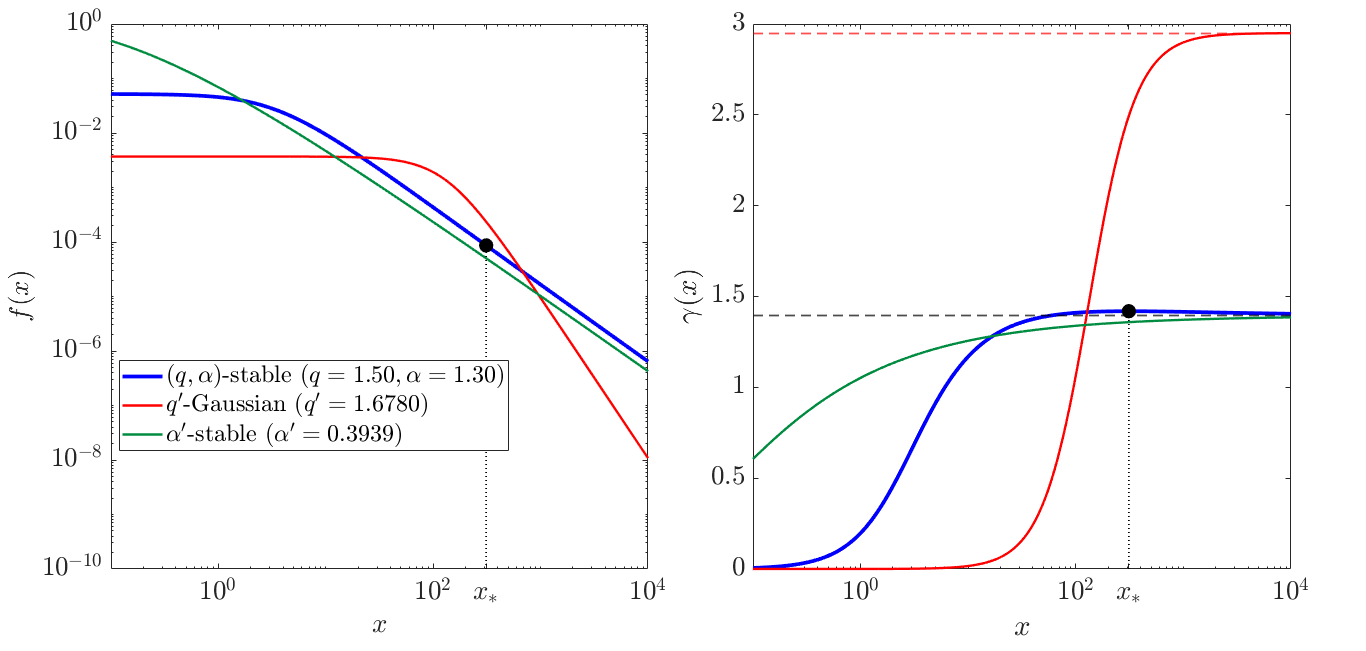}
\caption{The symmetric $(q,\alpha)$-stable distribution with the corresponding $q'$-Gaussian and $\alpha'$-stable distributions (left) and local logarithmic decay exponents (right). The filled black circles indicate the characteristic scale $x_*$.}
\label{fig:q50a30}
\end{figure}

\begin{figure}[htbp]
\centering
\includegraphics[width=\textwidth]{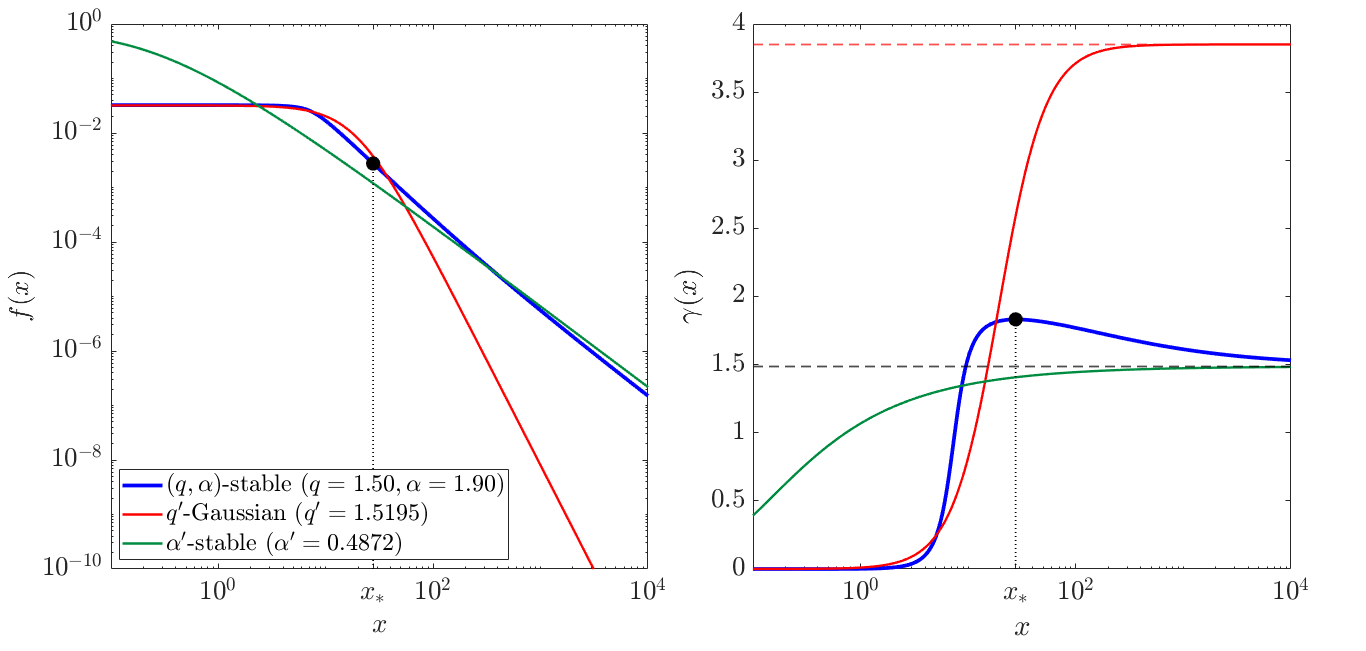}
\caption{The symmetric $(q,\alpha)$-stable distribution with the corresponding $q'$-Gaussian and $\alpha'$-stable distributions (left) and local logarithmic decay exponents (right). The filled black circles indicate the characteristic scale $x_*$.}
\label{fig:q50a90}
\end{figure}

\begin{figure}[htbp]
\centering
\includegraphics[width=\textwidth]{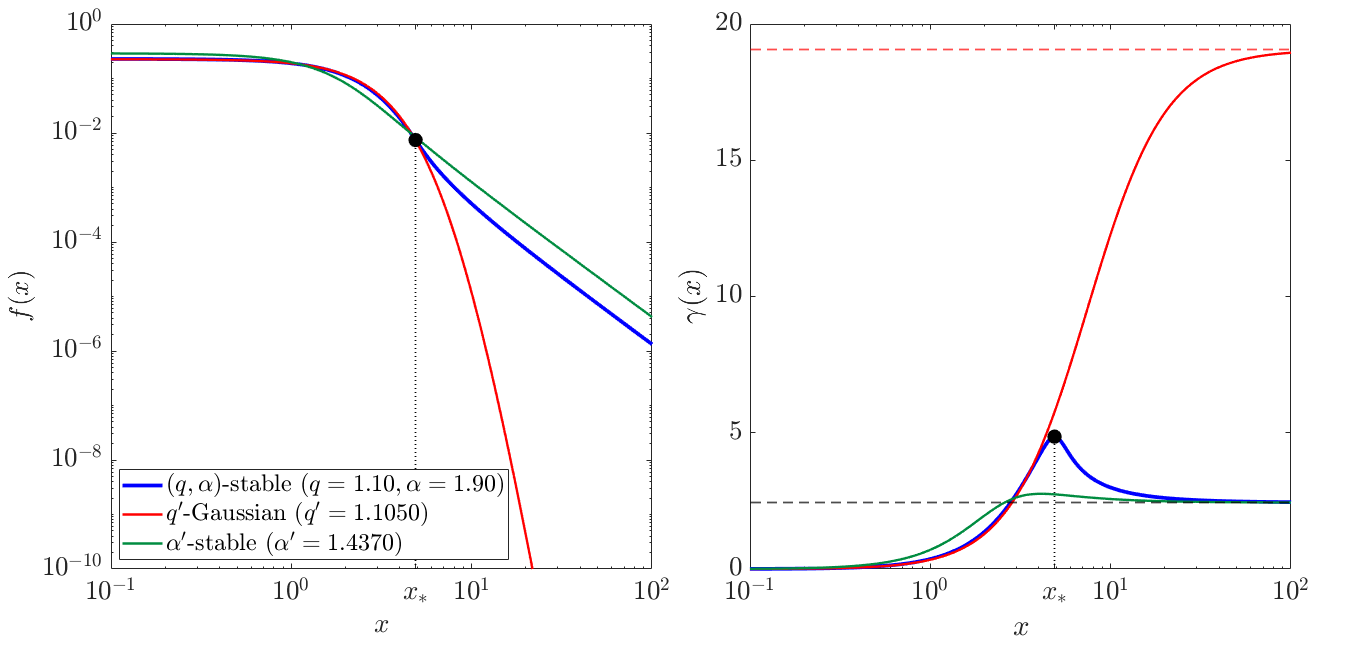}
\caption{The symmetric $(q,\alpha)$-stable distribution with the corresponding $q'$-Gaussian and $\alpha'$-stable distributions (left) and local logarithmic decay exponents (right). The filled black circles indicate the characteristic scale $x_*$.}
\label{fig:q10a90}
\end{figure}

The symmetric $(q,\alpha)$-stable distributions are compared with the corresponding $q'$-Gaussian and symmetric $\alpha'$-stable densities in Figs. \ref{fig:q05a95}--\ref{fig:q10a90}. In each figure, the left panel shows the probability density functions in a log--log representation, while the right panel displays the local logarithmic decay exponent $\gamma(x)=-\mathrm{d}\ln f(x)/\mathrm{d}\ln x$. The characteristic scale $x_*$, indicated by the filled black circles, corresponds to the inflection point of the logarithmic density and the maximum of its local decay exponent.

For $q=1.05$ and $\alpha=1.95$ (Fig. \ref{fig:q05a95}), the $(q,\alpha)$-stable density closely follows the corresponding $q'$-Gaussian over the central and intermediate regions. This agreement is also reflected in the local logarithmic exponents, which exhibit a similar increasing tendency up to the vicinity of $x_*$. Beyond this characteristic scale, however, the two distributions exhibit markedly different behavior. While the $q'$-Gaussian exponent increases monotonically towards its asymptotic value $2/(q'-1)$, the exponent of the $(q,\alpha)$-stable density decreases towards the far-tail value $1+\alpha'$. Consequently, the $\alpha'$-stable distribution provides the appropriate asymptotic description, although its density amplitude differs from that of the $(q,\alpha)$-stable distribution.

The situation changes considerably when $\alpha$ is reduced to $1.30$ while keeping $q=1.05$ fixed (Fig. \ref{fig:q05a30}). In this case, the $\alpha'$-stable density closely approximates the $(q,\alpha)$-stable density over almost the entire investigated spatial range. The local logarithmic exponent exhibits only a weak maximum, remaining close to the asymptotic exponent $1+\alpha'$ beyond the transition from the central region. Thus, the distinction between the intermediate and far-tail regimes becomes less pronounced, and the $\alpha'$-stable approximation becomes dominant over a substantially broader range of spatial scales.

For larger values of the deformation parameter, the relationship between the three distributions becomes more complex. In the case of $q=1.50$ and $\alpha=1.30$ (Fig. \ref{fig:q50a30}), the $q'$-Gaussian exhibits a substantially broader central region than the $(q,\alpha)$-stable density. Although the latter displays a well-defined transition from its central region to power-law decay, its local logarithmic exponent remains close to that of the $\alpha'$-stable distribution over a broad range of intermediate and large spatial scales. The maximum at $x_*$ is relatively weak and occurs at a considerably larger spatial scale than in the cases with $q$ close to unity. The $\alpha'$-stable distribution therefore provides a better description of the decay behavior over most of the intermediate and far-tail regions.

Increasing $\alpha$ to $1.90$ at fixed $q=1.50$ (Fig. \ref{fig:q50a90}) restores a more pronounced distinction between the two scaling regimes. The central parts of the $(q,\alpha)$-stable and $q'$-Gaussian densities nearly coincide, and their local logarithmic exponents exhibit a similar initial increase. However, the $(q,\alpha)$-stable exponent reaches a maximum at $x_*$ and subsequently decreases towards the $\alpha'$-stable asymptotic value. In contrast, the $q'$-Gaussian exponent continues to increase monotonically. The intermediate region can therefore be associated with $q'$-Gaussian-like behavior, whereas the far-tail region is governed by the $\alpha'$-stable decay.

An analogous crossover is observed for $q=1.10$ and $\alpha=1.90$ (Fig. \ref{fig:q10a90}). The $(q,\alpha)$-stable density and its local logarithmic exponent closely follow those of the $q'$-Gaussian up to the vicinity of the characteristic scale $x_*$. Beyond this scale, the local exponent decreases towards $1+\alpha'$, indicating the emergence of the $\alpha'$-stable far-tail regime. Compared with Fig. \ref{fig:q05a95}, the maximum logarithmic exponent is smaller, illustrating the sensitivity of the intermediate decay behavior to the deformation parameter $q$.

Overall, the results demonstrate that the relative importance of the $q'$-Gaussian-like intermediate regime and the $\alpha'$-stable-like far-tail regime depends strongly on both $q$ and $\alpha$. For $\alpha$ close to two, the $q'$-Gaussian provides a useful approximation of the central and intermediate regions, whereas decreasing $\alpha$ enhances the dominance of the $\alpha'$-stable behavior. The characteristic scale $x_*$ provides a quantitative measure of the transition between these regimes. It is important to emphasize, however, that the theoretical $q'$-Gaussian exponent $2/(q'-1)$ is not attained by the $(q,\alpha)$-stable density in the investigated cases. Instead, the intermediate $q'$-Gaussian-like behavior is manifested through the similarity of the local decay exponents over a finite spatial range. In contrast, the asymptotic convergence of the local exponent towards $1+\alpha'$ confirms the theoretically predicted far-tail scaling.

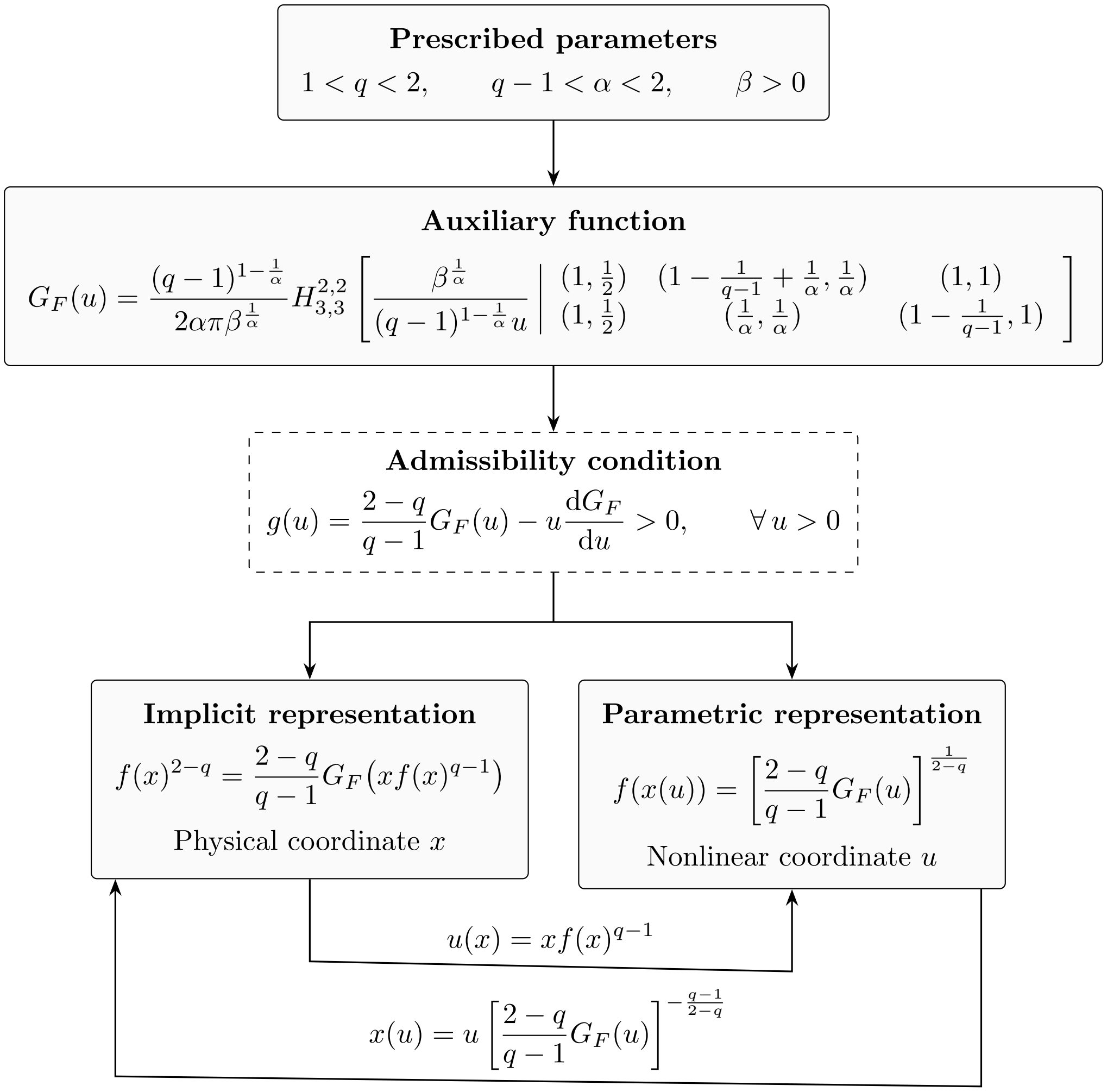
\begin{figure}[htbp]
\centering
\begin{tikzpicture}[
    font=\small,
    >=Stealth,
    node distance=8mm,
    block/.style={
        draw,
        rounded corners=2pt,
        align=center,
        inner sep=8pt,
        fill=gray!4
    },
    condition/.style={
        draw,
        dashed,
        rounded corners=2pt,
        align=center,
        inner sep=6pt
    },
    arrow/.style={->,semithick}
]

\node[block] (parameters) {
    \textbf{Prescribed parameters}\\[3pt]
    $1<q<2,\qquad q-1<\alpha<2,\qquad \beta>0$
};

\node[block,below=of parameters] (fox) {
    \textbf{Auxiliary function}\\[6pt]
    $\displaystyle
    G_F(u)=
    \frac{(q-1)^{1-\frac{1}{\alpha}}}
    {2\alpha\pi\beta^{\frac{1}{\alpha}}}
    H_{3,3}^{2,2}
    \left[
    \frac{\beta^{\frac{1}{\alpha}}}
    {(q-1)^{1-\frac{1}{\alpha}}u}
    \left|
    \begin{array}{ccc}
    (1,\frac12)&
    (1-\frac{1}{q-1}+\frac1\alpha,\frac1\alpha)&
    (1,1)\\
    (1,\frac12)&
    (\frac1\alpha,\frac1\alpha)&
    (1-\frac{1}{q-1},1)
    \end{array}
    \right.
    \right]
    $
};

\node[condition,below=of fox] (regularity) {
    \textbf{Admissibility condition}\\[4pt]
    $\displaystyle
    g(u)=\frac{2-q}{q-1}G_F(u)
    -u\frac{\mathrm{d}G_F}{\mathrm{d}u}>0,
    \qquad \forall\,u>0
    $
};

\node[block,below left=13mm and 3mm of regularity.south]
    (implicit) {
    \textbf{Implicit representation}\\[5pt]
    $\displaystyle
    f(x)^{2-q}
    =\frac{2-q}{q-1}
    G_F\!\left(xf(x)^{q-1}\right)
    $\\[6pt]
    Physical coordinate $x$
};

\node[block,below right=13mm and 3mm of regularity.south]
    (parametric) {
    \textbf{Parametric representation}\\[5pt]
    $\displaystyle
    f(x(u))=
    \left[
    \frac{2-q}{q-1}G_F(u)
    \right]^{\frac{1}{2-q}}
    $\\[6pt]
    Nonlinear coordinate $u$
};

\draw[arrow] (parameters) -- (fox);
\draw[arrow] (fox) -- (regularity);

\coordinate (branch) at
    ($(regularity.south)+(0,-6mm)$);

\draw[semithick] (regularity.south) -- (branch);
\draw[arrow] (branch) -| (implicit.north);
\draw[arrow] (branch) -| (parametric.north);

\coordinate (forwardL) at
    ($(implicit.south)+(0,-10mm)$);

\coordinate (forwardR) at
    ($(parametric.south)+(0,-10mm)$);

\draw[arrow]
    (implicit.south)
    -- (forwardL)
    -- node[midway,above]
    {$\displaystyle
    u(x)=xf(x)^{q-1}
    $}
    (forwardR)
    -- (parametric.south);

\coordinate (inverseR) at
    ($(parametric.south east)+(-3mm,-24mm)$);

\coordinate (inverseL) at
    ($(implicit.south west)+(3mm,-24mm)$);

\draw[arrow]
    ($(parametric.south east)+(-3mm,0)$)
    -- (inverseR)
    -- node[midway,above]
    {$\displaystyle
    x(u)=u\left[
    \frac{2-q}{q-1}G_F(u)
    \right]^{-\frac{q-1}{2-q}}
    $}
    (inverseL)
    -- ($(implicit.south west)+(3mm,0)$);

\end{tikzpicture}

\caption{Operational scheme for the reconstruction of symmetric
$(q,\alpha)$-stable probability densities through the implicit
inverse $q$-Fourier transform. For prescribed parameters satisfying
the admissibility conditions, the Fox $H$-function representation
of the auxiliary function $G_F(u)$ establishes the correspondence
between the implicit representation in the physical coordinate
$x$ and the parametric representation in the nonlinear coordinate
$u$. The two representations are connected through the forward
and inverse nonlinear coordinate transformations.}
\label{fig:operational_inverse}
\end{figure}

\section{Conclusions}

In this study, we introduced an implicit inverse $q$-Fourier
transform for a class of symmetric probability density functions
based on the Mellin transform. The approach reformulates the
nonlinear inversion problem in terms of a Mellin--Barnes integral,
leading to an implicit analytical representation of symmetric
$(q,\alpha)$-stable densities in terms of the Fox $H$-function.
Injectivity was established within an admissible function class
characterized by the strict monotonicity of the nonlinear
coordinate transformation. For symmetric $(q,\alpha)$-stable
distributions, a necessary and sufficient admissibility criterion
was derived, combining the parameter restriction $\alpha>q-1$
with global positivity and regularity conditions.
An important feature of the proposed formulation is that the
same deformation parameter $q$ characterizes both the forward
and inverse transformations, establishing a consistent
correspondence between real and $q$-Fourier space.
Within the admissible class, the reconstruction requires no
additional information beyond the prescribed $q$-Fourier
transform and the value of $q$.

The operational structure of the proposed inversion procedure
applied to the symmetric $(q,\alpha)$-stable distribution is summarized in Fig.~\ref{fig:operational_inverse}.
For prescribed values of $q$, $\alpha$, and $\beta$ satisfying
the admissibility conditions, the reconstruction reduces to
the evaluation of a single Fox $H$-function. The resulting
density can be obtained either implicitly in the physical
coordinate $x$ or explicitly in parametric form through the
nonlinear coordinate $u$.

The symmetric $(q,\alpha)$-stable distributions exhibits distinct scaling
regimes, characterized by $q'$-Gaussian behavior
at intermediate scales and $\alpha'$-stable power-law decay
in the far tail. The Mellin--Barnes representation enables
the analytical characterization of the asymptotic decay
and the derivation of an implicit analytical condition
for the stationary point of the local logarithmic decay
exponent. The latter provides a quantitative characterization
of the intermediate scaling regime and its transition
towards the asymptotic behavior. The classical symmetric
$\alpha$-stable distributions are consistently recovered
in the limit $q\to1^+$.

Future research should address the global validity of the
derived admissibility conditions throughout the parameter
domain and extend the proposed inversion procedure to broader
classes of probability density functions. In particular, the
preservation of the deformation parameter $q$ under forward
and inverse transformations may provide a consistent framework
for the representation and reconstruction of non-Gaussian
signals in a generalized transform space. Extensions to joint
probability densities and time-dependent statistical
descriptions may further enable applications to systems
characterized by strong statistical correlations and
long-range dependence.

\bibliographystyle{plain}
\bibliography{references}

\end{document}